\documentclass[twocolumn,floats,floatfix,nofootinbib,aps,pra]{revtex4-2}

\usepackage{amsfonts,amssymb,amsmath,amsbsy}
\usepackage{physics}
\usepackage{color,calc}
\usepackage[normalem]{ulem}
\usepackage{bm}
\usepackage{array}
\usepackage{booktabs}
\usepackage{graphicx}
\usepackage{graphics}
\usepackage{eepic,epsfig}
\usepackage[breaklinks,hidelinks,colorlinks=true,linkcolor=blue,citecolor=blue,filecolor=blue,urlcolor=blue]{hyperref}
\usepackage[table, dvipsnames]{xcolor}
\usepackage{colortbl}

\usepackage{subcaption}
\usepackage{siunitx}

\usepackage[dvipsnames]{xcolor}
\definecolor{myblue}{RGB}{0, 0, 255}
\definecolor{darkblue}{rgb}{0,0,0.55}
\definecolor{darkgreen}{rgb}{0,0.39,0}

\newcommand{\comment}[1]{}

\usepackage[toc,page]{appendix}

\usepackage{microtype}

\usepackage{tikz}
\usetikzlibrary{arrows.meta, decorations.pathmorphing}
\usepackage{subcaption}

\definecolor{RED}{rgb}{1,0,0}

\def\be{ \begin{equation} }
\def\ee{ \end{equation} }
\def\bea{ \begin{eqnarray} }
\def\eea{ \end{eqnarray} }
\def\bse{ \begin{subequations} }
\def\ese{ \end{subequations} }
\def\ba{ \begin{array} }
\def\ea{ \end{array} }
\def\bt{ \begin{tabular} }
\def\et{ \end{tabular} }

\def\to{\rightarrow}

\long\def\/*#1*/{}

\begin{document}

\title{Ultra-broadband, ultra-narrowband, and ultra-passband variable composite polarization half-wave plates for horizontal-to-vertical polarization conversion: achromatic polarization retarders and chromatic polarization filters}

\author{Hayk L. Gevorgyan\textsuperscript{\hyperref[1]{1},\hyperref[2]{2},\hyperref[3]{3}}}
\email{hayk.gevorgyan@aanl.am}
\affiliation{
\phantomsection\label{1}{\textsuperscript{1}Quantum Technologies Division, Alikhanyan National Laboratory (Yerevan Physics Institute), 2 Alikhanyan Brothers St., 0036 Yerevan, Armenia}\\
\phantomsection\label{2}{\textsuperscript{2}Experimental Physics Division, Alikhanyan National Laboratory (Yerevan Physics Institute), 2 Alikhanyan Brothers St., 0036 Yerevan, Armenia}\\
\phantomsection\label{3}{\textsuperscript{3}Matinyan Center for Theoretical Physics, Alikhanyan National Laboratory (Yerevan Physics Institute), 2 Alikhanyan Brothers St., 0036 Yerevan, Armenia}}

\email{hayk.gevorgyan@aanl.am}

\date{\today }

\begin{abstract}
Composite pulses, a flexible quantum control technique, is applied in polarization optics, where, instead of conventional pulse areas and composite phases of pulses, phase-shifts and rotation angles of wave-plates are optimized. In our last paper on ultra-broadband (Ultra-BB), ultra-narrowband (Ultra-NB), and ultra-passband (Ultra-PB) composite polarization half-wave plates \cite{gevorgyan2025}, we optimize them for Ultra-BB, Ultra-NB, and Ultra-PB conversion efficiency profiles, while, it turns out that they are variable rotations on the Bloch-Poincar\'e sphere and work for left-to-right circular polarization conversion only, since the used overall Jones matrix was in left-right circular polarization basis. 

This paper resolves this shortcoming by investigating Ultra-BB, Ultra-NB, and Ultra-PB composite polarization half-wave plates for horizontal-to-vertical polarization conversion. The first class (Ultra-BB) can be applied as achromatic polarization retarders, when one can construct chromatic polarization filters with the second class (Ultra-NB) placed between two crossed linear polarizers. 

\end{abstract}

\maketitle

\section{Introduction}

Interestingly, Composite Pulses (CPs), a term established in the context of nuclear magnetic resonance (NMR), were originally introduced in polarization optics (PO) \cite{west1949,
destriau1949}. Then it is subsequently extensively classified and developed within NMR \cite{wimperis1994,levitt1986,levitt2007,wimperis1990,levitt1979,freeman1997,abraham1961}. Nowadays, it is known as a powerful and versatile quantum control technique and finds widespread applications across both quantum and classical physics. For instance,  qubit control in systems such as trapped ions \cite{gulde2003, schmidt-kaler2003, haffner2008, timoney2008, monz2009, shappert2013, mount2015}, neutral atoms \cite{rakreungdet2009}, doped solids \cite{schraft2013, bruns2018, genov2017}, nitrogen-vacancy (NV) centers in diamond \cite{rong2015, said2009}, and quantum dots \cite{wang2012, kestner2013, wang2014, zhang2017}; high-precision optical clocks \cite{zanon-willette2018}, cold-atom interferometry \cite{butts2013, dunning2014, berg2015}, optically dense atomic ensembles \cite{demeter2016}, magnetometry \cite{aiello2013}, optomechanics \cite{ventura-velazquez2019}, Josephson junctions \cite{collin2004}, magentic resonance imaging \cite{collins2007}, quantum computation with NMR \cite{cummins2000, jones2009}, the generation of entanglement \cite{said2009}, quantum teleportation \cite{riebe2004, barrett2004},  molecular spectroscopy \cite{scherer1991}. Besides, artificial intelligence technique, known as deep neural networks, is used for the design of CPs  \cite{yang2018, shi2024}. Robust, ultrahigh-fidelity composite rotation and phase quantum gates based on CPs have been developed, theoretically achieving performance beyond the quantum-computation benchmark \cite{gevorgyan2021, gevorgyan2024}. Narrowband and passband rotational quantum gates as an indicators of pulse area errors are established in \cite{gevorgyan2024n}. Deterministic generation of arbitrary ultrasmall excitation of quantum systems using CPs is proposed in \cite{gevorgyan2023} with application in quantum information processing: fine-tuning of quantum gates, and in quantum communication: DLCZ (Duan-Lukin-Cirac-Zoller) protocol and Dicke states in cold atomic ensembles or trapped ions by global collective addressing. There is a theoretical proposal \cite{gevorgyan2023p} of broadband composite nonreciprocal polarisation wave plates using CPs with application in optical isolators. The thesis is devoted to the \emph{Design of Composite Pulse Sequences for Quantum Tecnnologies} \cite{gevorgyanthesis2023}. A proposal for employing polarization optics and quantum control techniques in quantum image processing applications was shortly presented in \cite{GevorgyanPrashant2025}. New designs of polarization controllers performing arbitrary-to-arbitrary
polarization transformations are presented in \cite{GevorgyanRangelov2025}.
PB composite sequences provide optical switching for electro-optic modulators within Mach–Zehnder interferometers, with protection against drive noise in both the on and off states of the switch \cite{bulmer2020}.

In quantum control, a composite pulse sequence is a finite train of pulses with specified pulse areas and relative phases. 
From the engineering point of view in NMR, it is common to divide CPs into the three main classes --- broadband (BB), narrowband (NB) and passband (PB), given by Wimperis \cite{wimperis1990, wimperis1994}. From the point of view of mathematics, the CPs can be represented as composite rotations on the Bloch-Poincaré sphere. Furthermore, Levitt \cite{levitt1986, levitt2007} made subclassification of broadband CPs into \emph{variable} (class B) and \emph{constant} (phase-distortionless, fully-compensating or class A) \emph{rotations}.

Constant-rotation composite pulses (CPs) are independent of the initial state and preserve the phase of the overall propagator against distortions over a broad range of errors. In this sense, they are universal, as they operate uniformly across the entire Bloch sphere, making them particularly suitable for quantum computing (QC) applications \cite{gevorgyan2021, gevorgyan2024}. In contrast, variable-rotation CPs are initial-state dependent and are designed to operate only within a specific state basis.

Within the quantum-classical analogy between quantum optics and polarization optics \cite{gevorgyan2025}, a composite pulse sequence is equivalent to a composite polarization-retarder sequence, consisting of a finite train of retarders characterized by specific phase shifts and rotation angles. The desired spectral properties, such as broadness, narrowness, or passband characteristics, can be further enhanced at the expense of polarization-conversion efficiency (or transition probability in quantum optics) by employing ultra-BB, ultra-NB, and ultra-PB pulses \cite{gevorgyan2022, gevorgyan2025, gevorgyanthesis2023}. These sequences exhibit alternating-top and/or alternating-bottom conversion-efficiency profiles, analogous to the NB2, BB2, and PB2 pulse sequences introduced by Wimperis \cite{wimperis1994}. Such \emph{ultra-sequences} implement variable rotations and are suitable for applications in which ultrahigh precision is not a primary requirement.

The present paper is devoted to \emph{ultra-sequences} for polarization optics. Furthermore, ultra-BB, ultra-NB, and ultra-PB variable composite polarization half-wave plates for horizontal-to-vertical polarization conversion, with an application into achromatic polarization retarders and chromatic polarization filters. Similar research is curried out in \cite{peters2012, ivanov2012, dimova2014, rangelov2015}. 

\section{Jones matrices and background}
The Jones matrix of a retarder in the LR basis (left-right polarization basis), characterized by a phase retardation (or simply phase shift $\varphi = \frac{2\pi}{\lambda_0}(n_e-n_o)L = \frac{2\pi \nu_0}{c}(n_e-n_o)L$) between the ordinary and extraordinary rays and an optical-axis orientation angle (or simply rotation angle $\theta$), reads
\be\label{J}
\textbf{J}_{\theta}(\varphi) = \left[ \begin{array}{cc} \cos\left( \frac{\varphi}{2} \right) & i \sin\left( \frac{\varphi}{2} \right) e^{2 i \theta} \\ i \sin\left( \frac{\varphi}{2} \right) e^{-2 i \theta}  & \cos\left( \frac{\varphi}{2} \right) \end{array}\right],
\ee
where $\lambda_0$ denotes the vacuum wavelength, $n_e$ and $n_o$ are the refractive indices along the fast and slow optical axes, respectively, and $L$ represents the retarder thickness.

Composite retarder sequence in LR basis writes
\be\label{JonesLR}
\textbf{J}^{LR}_{N} = \textbf{J}_{\theta_{N}}(\varphi_N) \cdots \textbf{J}_{\theta_{3}}(\varphi_3) \textbf{J}_{\theta_{2}}(\varphi_2) \textbf{J}_{\theta_{1}}(\varphi_1),
\ee
where the light passes wave-plates from $\varphi_1$ to $\varphi_N$ as
\be\label{Design}
({\varphi_1})_{\theta_{1}}({\varphi_2})_{\theta_{2}}
({\varphi_3})_{\theta_{3}} \ldots
({\varphi_N})_{\theta_{N}}.
\ee

Form. \eqref{JonesLR} writes in HV basis as

\be\label{JonesHV}
\textbf{J}^{HV}_{N} = \textbf{W} \textbf{J}_{\theta_{N}}(\varphi_N) \cdots \textbf{J}_{\theta_{3}}(\varphi_3) \textbf{J}_{\theta_{2}}(\varphi_2) \textbf{J}_{\theta_{1}}(\varphi_1) \textbf{W}^\dagger
\ee
where 
\be
\textbf{W} = \frac{1}{\sqrt{2}} \left[ \begin{array}{cc} 1 & 1 \\ -i & i \end{array}\right]
\ee
is a transformation matrix.

\section{Method}
Let's denote phase-shift deviation as $\epsilon$. It appears in all the Jones matrices as $\varphi_j \to \varphi_j (1 + \epsilon)$ in \eqref{JonesHV} and overall Jones matrix for a composite retarder reads as 
\be
\textbf{J}^{HV}_{N} (\epsilon) = \left[ \begin{array}{cc} J_{11} (\epsilon) & J_{12} (\epsilon) \\
- J^{\ast}_{12} (\epsilon) & J^{\ast}_{11} (\epsilon) \end{array}\right],
\ee
where $\textbf{J}^{HV}_{N} (\epsilon)$ is SU(2) matrix, and $J_{11} (\epsilon)$ and $J_{12} (\epsilon)$ are the complex-valued Cayley-Klein parameters satisfying $\abs{J_{11} (\epsilon)}^2+\abs{J_{12} (\epsilon)}^2 = 1$.

Polarization conversion efficiency in HV basis reads as
\be
I (\epsilon) = 1 - \abs{J_{11} (\epsilon)}^2 = \abs{J_{12} (\epsilon)}^2 ,
\ee
and conversion efficiency full area as
\be\label{coneffarea}
A[-1, 1] = \int\limits_{-1}^{1} I(\epsilon) \,d \epsilon,
\ee
or portion from it
\be\label{coneffareaportion}
A[i, j] = \int\limits_{i}^{j} I(\epsilon) \,d \epsilon.
\ee
The random search algorithm for composite rotation angles,
based on the minimization of the following merit functions (M.F.)
subject to a constraint (C.), is used to achieve Ultra-BB,
Ultra-NB, and Ultra-PB half-wave plates using standard routines
in \textsc{Mathematica}:

\begin{itemize}
    \item M.F. is $1/\abs{A[-1,1]}$, targeting ultra-broadband
    wave plates.

    \item M.F. is $\abs{A[-1,1]}$, targeting ultra-narrowband
    wave plates.

    \item M.F. is
    $\abs{1- A[-1/2,1/2]}
    +\abs{A[-1,-1/2]+A[1/2,1]}$,
    targeting ultra-passband wave plates.

    \item C. is the same for all the cases:
    $I(0)=1$, corresponding to half-wave plates.
\end{itemize}

\section{Composite Retarders}
To achieve composite half-wave plates, the sequence of half-wave plates is used according to Eq.~\eqref{Design}
\be
\pi_{\theta_{1}}\pi_{\theta_{2}}
\pi_{\theta_{3}} \ldots
\pi_{\theta_{N}}.
\ee

A single half-wave plate in HV basis reads as
\be
\pi_{45^\circ}.
\ee

In the case of Ultra-BB, the design simplifies to
\be\label{UltraBB}
\pi_{\theta_{1}}\pi_{\theta_{2}} \ldots \pi_{\theta_{(N-1)/2}} \pi_{45^\circ} \pi_{90^\circ -\theta_{(N-1)/2}} \ldots \pi_{90^\circ - \theta_{2}}\pi_{90^\circ - \theta_{1}}.
\ee

In the case of Ultra-NB, the design simplifies to
\be\label{UltraNB}
\pi_{\theta_{1}}\pi_{\theta_{2}} \ldots \pi_{\theta_{(N-1)/2}} \pi_{\theta_{(N+1)/2}} \pi_{\theta_{(N-1)/2}} \ldots \pi_{\theta_{2}} \pi_{\theta_{1}}.
\ee

In the case of Ultra-PB, the design simplifies to
\be\label{UltraPB}
\pi_{45^\circ} (2\pi)_{\theta_{1}}(2\pi)_{\theta_{2}} \ldots (2\pi)_{\theta_{N-1}} .
\ee

\begin{figure*}[htb]
\centering
\includegraphics[width=\textwidth]{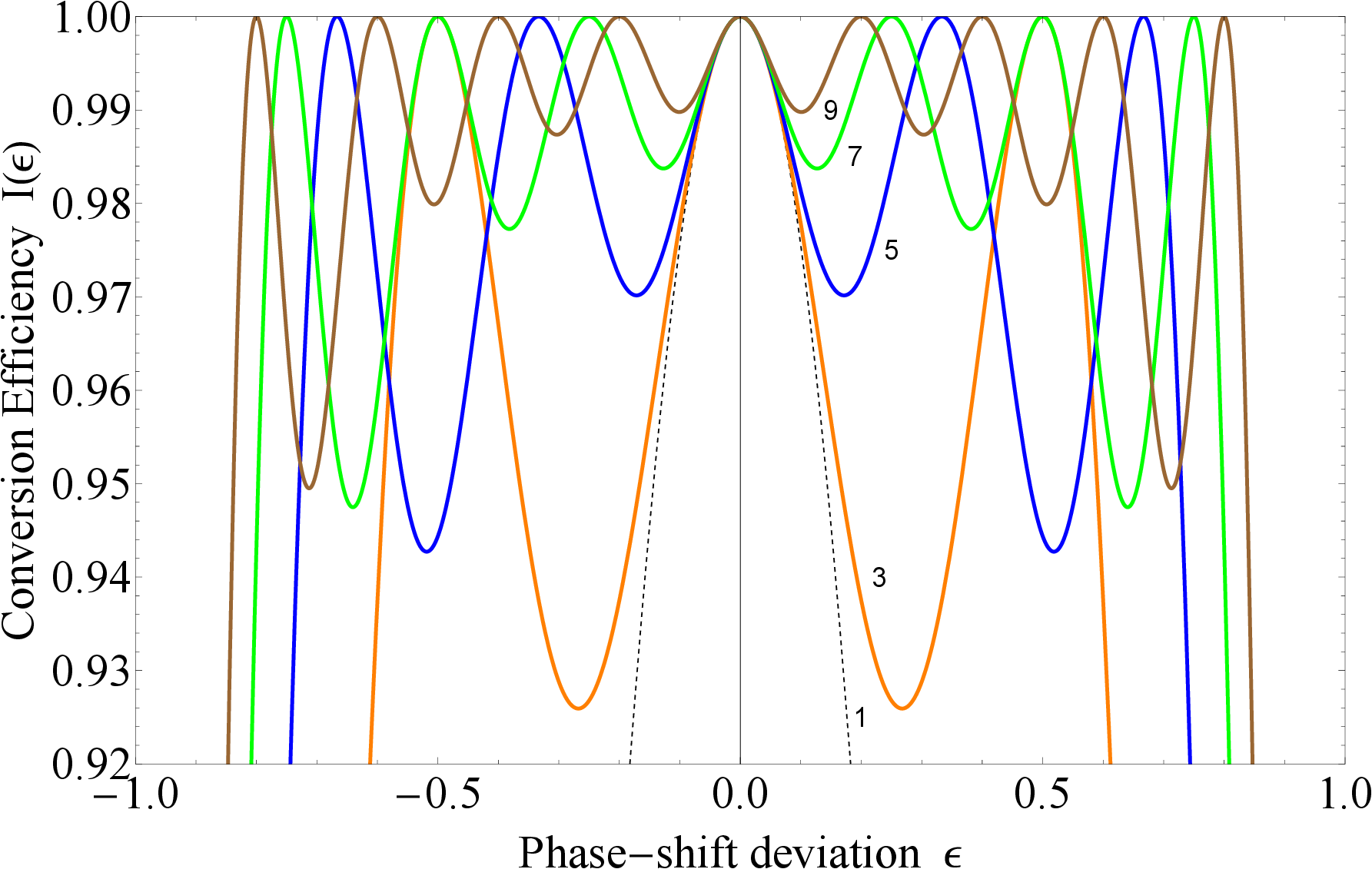}
\caption{ Conversion Efficiency $I(\epsilon)$ of ultra-broadband composite half-wave plates in HV basis.
The numbers $N$ on the curves refer to composite sequences Ultra-BB$N$ (named Bat$N$) listed in Table~\ref{Table:Ultra-BB}. The curves have $k = N-1$ alternations on the top of the plot. \color{black}}
\label{fig:Ultra-BB}
\end{figure*}

The conversion efficiency profile for Ultra-BB, Ultra-NB, and Ultra-PB half-wave plates is illustrated in Figs.~\ref{fig:Ultra-BB},~\ref{fig:Ultra-NB}, and ~\ref{fig:Ultra-PB}, respectively. The corresponding rotation angles and precision measures are shown in Tables~\ref{Table:Ultra-BB},~\ref{Table:Ultra-NB}, and~\ref{Table:Ultra-PB}.

\section{Composite Polarization Filters}

An ideal linear polarizer whose transmission axis is rotated by an angle $\lambda$ relative to the horizontal axis in the HV basis reads as
\be
\textbf{P}[\lambda] = \begin{pmatrix}
\cos^2{\lambda} & \sin{\lambda} \cos{\lambda} \\ \sin{\lambda} \cos{\lambda} & \sin^2{\lambda}
\end{pmatrix}.
\ee

Hence, a horizontal polarizer reads as $\textbf{P}[0]$:
\be
\textbf{P}_1 = \begin{pmatrix}
1 & 0 \\ 0 & 0
\end{pmatrix},
\ee
and a vertical analyzer $\textbf{P}[\pi/2]$ as
\be
\textbf{P}_2 = \begin{pmatrix}
0 & 0 \\ 0 & 1
\end{pmatrix} .
\ee

\begin{figure*}[htb]
\centering
\includegraphics[width=\textwidth]{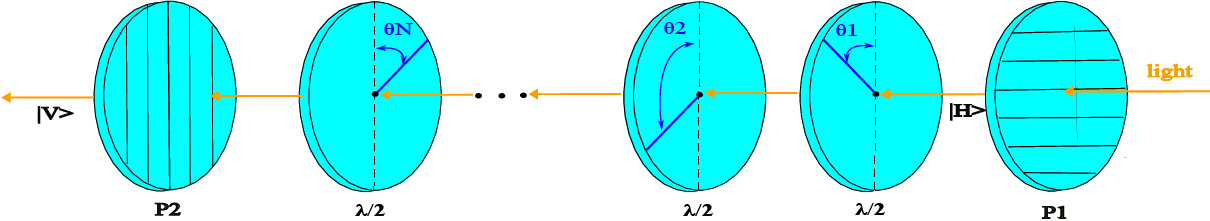}
\caption{Schematic representation of polarization filter constructed from a sequence of $N$ half-wave plates ($\lambda/2$) with rotation angles, correspondingly from $\theta_1$ to $\theta_N$, sandwiched between a horizontal polarizer (P1) and a vertical analyzer (P2).  \color{black}}
\label{fig:filters}
\end{figure*}

\begin{figure*}[htb]
\centering
\includegraphics[width=\textwidth]{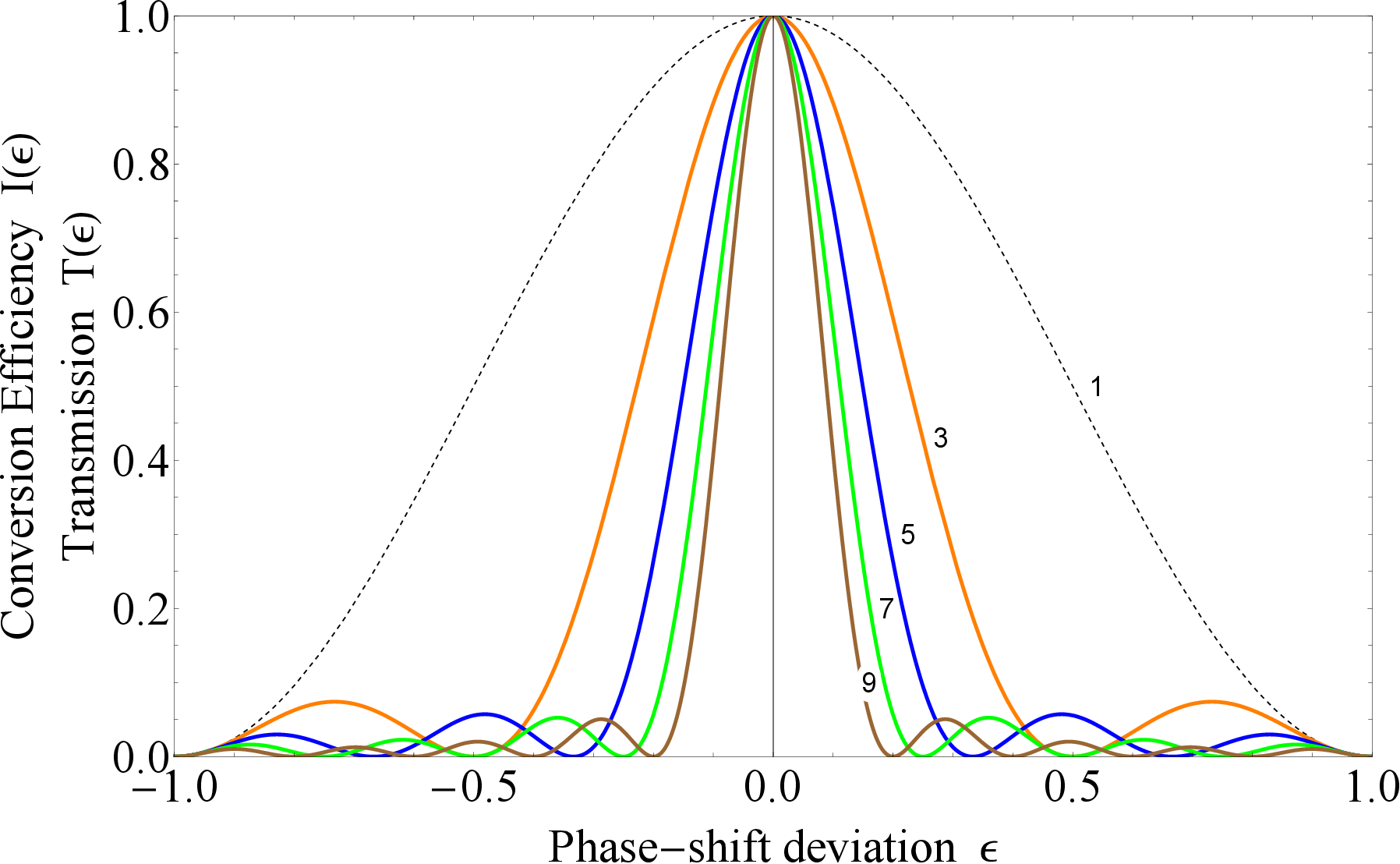}
\caption{ Conversion Efficiency $I(\epsilon)$ of ultra-narrowband composite half-wave plates in HV basis.
The numbers $N$ on the curves refer to composite sequences Ultra-NB$N$ (named Snake$N$) listed in Table~\ref{Table:Ultra-NB}. The curves have $k = N-1$ alternations on the bottom of the plot. Transmission $T(\epsilon)$ of a composite polarization filters constructed using Snake$N$ half-wave plates sandwiched between crossed polarizers (see \ref{fig:filters}). \color{black}}
\label{fig:Ultra-NB}
\end{figure*}

The configuration in Fig.~\ref{fig:filters} reads as 
\be
\tau (\epsilon) = \textbf{P}_2.\textbf{J}^{HV}_{N}(\epsilon).\textbf{P}_1 |in\rangle = \textbf{P}_2.\textbf{J}^{HV}_{N}(\epsilon).|H\rangle.
\ee

The transmission of the composite polarization filter reads
\be
T (\epsilon) = \norm{\tau (\epsilon)}^2 = \abs{J_{12} (\epsilon)}^2 = I (\epsilon),
\ee
where Ultra-NB (Snake$N$) sequences are used for $\textbf{J}^{HV}_{N} (\epsilon)$.

Ultra-narrowband transmission $T(\epsilon)$ of composite polarization filters using scheme in Fig.~\ref{fig:filters} and Snake$N$ retarders from Table~\ref{Table:Ultra-NB} is shown in Fig.~\ref{fig:Ultra-NB}.

\section{Conclusions}
We presented a number of CP sequences consisting of $\pi$ pulses for conversion of the polarization state from $\ket{H}$ to $\ket{V}$ in ultra-broadband, ultra-narrowband, and ultra-passband manners, according to the phase retardation deviation $\epsilon$. To do that we used standard routines in \textsc{Mathematica} package. Results are similar to ones in \cite{gevorgyan2025}. Important addition is the achievement of composite polarization filters using Snake$N$ pulses. FWHM of $0.178\pi$ in terms of phase retardation (or $0.178\nu_0$ in terms of frequency) of a composite polarization filter is achieved by Snake$9$ composite polarization retarder.  

Achromatic composite polarization retarders based on Bat$N$ pulses offer promising opportunities for operation over an ultrabroad spectral range (see Table~\ref{Table:ultrabroadband-waveplates}), extending from the ultraviolet to the mid-infrared. By increasing the number of retarders, their operational bandwidth could be further extended beyond the transparency limits of conventional quartz waveplates. We anticipate that the proposed derivation method can be generalized to construct even longer composite waveplate sequences. Furthermore, the resulting designs could be implemented using materials with broader transparency windows, such as sapphire and magnesium fluoride (MgF$_2$), as well as emerging optical materials and metamaterials.

\begin{table*}[tbph]
\begin{tabular}{|c|c|c|c|c|}
\hline
 & \multicolumn{4}{c|}{\bfseries Conversion efficiency} \\
{\bfseries Name } & \multicolumn{4}{c|}{\bfseries $I(\lambda{'})=90\%$ wavelength range} \\
& \multicolumn{4}{c|}{\bfseries for a central wavelength (in [nm])} \\ 
\cline{2-5}
& {\bfseries $\lambda_0$=\SI{300}{\nano\meter}} & {\bfseries $\lambda_0$=\SI{350}{\nano\meter}} & {\bfseries $\lambda_0$=\SI{532}{\nano\meter}} & {\bfseries $\lambda_0$=\SI{633}{\nano\meter}} \\
\hline
single (HV) & 249.0 ÷ 377.4 \SI{}{\nano\meter} & 290.5 ÷ 440.3  \SI{}{\nano\meter} & 441.5 ÷ 669.2 \SI{}{\nano\meter} & 525.3 ÷ 796.2 \SI{}{\nano\meter} \\
\rowcolor{lime}%
Bat3 (HV) & 184.7 ÷ 797.9 \SI{}{\nano\meter} & 215.5 ÷ 930.9 \SI{}{\nano\meter} & 327.6 ÷ 1414.9 \SI{}{\nano\meter} & 389.8 ÷ 1683.5 \SI{}{\nano\meter}\\
\rowcolor{White}%
Bat5 (HV) & 171.2 ÷ 1209.7 \SI{}{\nano\meter} & 199.8 ÷ 1411.3 \SI{}{\nano\meter} & 303.7 ÷ 2145.2 \SI{}{\nano\meter} & 361.3 ÷ 2552.4 \SI{}{\nano\meter} \\
\rowcolor{lime}%
Bat7 (HV) & 165.3 ÷ 1621.6 \SI{}{\nano\meter} & 192.8 ÷ 1891.9 \SI{}{\nano\meter} & 293.1 ÷ 2875.7 \SI{}{\nano\meter} & 348.8 ÷ 3421.6 \SI{}{\nano\meter}\\
\rowcolor{White}%
Bat9 (HV) & 162.0 ÷ 2027.0 \SI{}{\nano\meter} & 189.0 ÷ 2364.9 \SI{}{\nano\meter} & 287.3 ÷ 3594.6 \SI{}{\nano\meter} & 341.8 ÷ 4277.0 \SI{}{\nano\meter}\\
\hline
\end{tabular}
\captionsetup{justification=raggedright,singlelinecheck=false} 
\caption{The Bat$N$ composite polarization wave-plates' theoretical performance and proposed operation in the ultra-broad range from UV to mid IR till $N=9$ for the chosen central wavelength $\lambda_0$ of the constituent single wave-plates.}
\label{Table:ultrabroadband-waveplates}
\end{table*}

\begin{table*}[tbph]
\begin{tabular}{|c|c|c|c|c|c|}
\hline
{\bfseries Name } & {\bfseries Retarders } & {\bfseries Number of} & {\bfseries $\abs{A[-1,1]}$} & {\bfseries Rotation angles } & {\bfseries Conversion efficiency} \\
& & {\bfseries alternations $k$} & {\bfseries {cf. \eqref{coneffarea}}} & {\bfseries $\theta_1,\theta_2,\theta_3, \ldots, \theta_{(N-1)/2}$} & {\bfseries $I(\epsilon)=90\%$} \\
 & & {\bfseries (inflection points)} & & {\bfseries (according to \eqref{UltraBB})} & {\bfseries broadness range}\\
\hline
single (HV) & 1 & 0 & $1$ & $45^\circ$ & $[0.795\pi, 1.205\pi]$\\
\rowcolor{lime}%
Bat3 (HV) & 3 & 2 & $1.5$ & $70.91^\circ$ & $[0.376\pi, 1.624\pi]$\\
\rowcolor{white}%
Bat5 (HV) & 5 & 4 & $1.(6)$ & $48.16^\circ, 6.18^\circ$ & $[0.248\pi, 1.752\pi]$\\
\rowcolor{lime}%
Bat7 (HV) & 7 & 6 & $1.75$ & $28.81^\circ, 37.58^\circ, 179.43^\circ$ & $[0.185\pi, 1.815\pi]$\\
\rowcolor{white}%
Bat9 (HV) & 9 & 8 & $1.8$ & $18.43^\circ, 40.75^\circ, 25.04^\circ, 0.46^\circ$ & $[0.148\pi, 1.852\pi]$\\
\hline
\end{tabular}
\captionsetup{justification=raggedright,singlelinecheck=false} 
\caption{
Rotation angles of ultra-broadband composite half-wave plates, which produce ultra-broadband conversion efficiency profiles in the ultra-broadband frequency (or phase retardation) range.
The last column gives the high-conversion efficiency range $[\pi (1-\epsilon_0), \pi (1+\epsilon_0)]$ of phase retardation deviation wherein the ultra-broadband conversion efficiency is above the value $0.9$. The term Bat$N$ is attributed to Ultra-BB$N$ composite pulses because of their resemblance in appearance. Note that the total number of alternations over the entire range is equal to the number of inflection points on either the left or right half of the range.}
\label{Table:Ultra-BB}
\end{table*}

\begin{table*}[tbph]
\begin{tabular}{|c|c|c|c|c|c|}
\hline
{\bfseries Name } & {\bfseries Retarders } & {\bfseries Number of} & {\bfseries $\abs{A[-1,1]}$} & {\bfseries Rotation angles } & {\bfseries FWHM: $I(\epsilon)=50\%$} \\
 & & {\bfseries alternations $k$} & {\bfseries {cf. \eqref{coneffarea}}} & {\bfseries $\theta_1,\theta_2,\theta_3, \ldots, \phi_{(N+1)/2}$} & {\bfseries conversion efficiency} \\
 & & {\bfseries (inflection points)} & & {\bfseries (according to \eqref{UltraNB})} & {\bfseries narrowness range}\\
\hline
single (HV) & 1 & 0 & $1$ & $45^\circ$ & $[0.5\pi, 1.5\pi]$\\
\rowcolor{pink}%
Snake3 (HV) & 3 & 2 & $0.5$ & $70.91^\circ, 96.83^\circ$ & $[0.772\pi, 1.228\pi]$\\
\rowcolor{white}%
Snake5 (HV) & 5 & 4 & $0.(3)$ & $48.17^\circ, 90.14^\circ, 128.97^\circ$ & $[0.851\pi, 1.149\pi]$\\
\rowcolor{pink}%
Snake7 (HV) & 7 & 6 & $0.25$ & $118.81^\circ, 110.04^\circ, 71.89^\circ, 26.32^\circ$ & $[0.889\pi, 1.111\pi]$\\
\rowcolor{white}%
Snake9 (HV) & 9 & 8 & $0.2$ & $20.1^\circ, 22.84^\circ, 16.91^\circ, 143.48^\circ, 123.62^\circ$ & $[0.911\pi, 1.089\pi]$\\
\hline
\end{tabular}
\captionsetup{justification=raggedright,singlelinecheck=false} 
\caption{
Rotation angles of ultra-narrowband composite half-wave plates, which produce ultra-narrowband conversion efficiency profiles in the ultra-narrowband frequency (or phase retardation) range.
The last column gives the full width at half maximum range $[\pi (1-\epsilon_0), \pi (1+\epsilon_0)]$ of phase retardation deviation narrowness wherein the ultra-narrowband conversion efficiency is above the value $0.5$. Note that the full conversion occurs at the center for zero phase-shift deviation $I(\epsilon=0)=1$. The term Snake$N$ is attributed to Ultra-NB$N$ composite pulses because of their resemblance in appearance. Note that the total number of alternations over the entire range is equal to the number of inflection points on either the left or right half of the range.}
\label{Table:Ultra-NB}
\end{table*}

\begin{table*}[tbph]
\begin{tabular}{|c|c|c|c|c|c|c|c|}
\hline
{\bfseries Notation } & {\bfseries Retarders; } & {\bfseries $k_b = k_n = k/2$}
& {\bfseries $\abs{A[-1/2,1/2]}$} & {\bfseries $\left|A[-1,-1/2] + \right.$} & {\bfseries Rotation angles } & {\bfseries C. E.} & {\bfseries Rectan-}\\
 & {\bfseries Total } & {\bfseries at the top /} & {\bfseries {cf. \eqref{coneffareaportion}}} & {\bfseries {$\left. A[1/2,1]\right|$}} & {\bfseries $\theta_1,\theta_2,\theta_3, \ldots, \theta_{N-1}$} & {\bfseries $I(\epsilon)=90\%$} & {\bfseries gularity} \\
 & {\bfseries retardation } & {\bfseries bottom} & & {cf. \eqref{coneffareaportion}}& {\bfseries (according to \eqref{UltraPB})} & {\bfseries range} & {\bfseries $\varkappa$}\\
\hline
single (HV) & 1; $\pi$ & 0 & $0.818$ & $0.182$ & $45^\circ$ & $[0.795\pi, 1.205\pi]$ & 1.36 \\
\rowcolor{Apricot}%
Octopus3 (HV) & 3; $5\pi$ & 2 & $0.921$ & $0.079$ & $101.1^\circ, 78.3^\circ$ & $[0.616\pi, 1.384\pi]$ & 3.45 \\
\rowcolor{White}%
Octopus5 (HV) & 5; $9\pi$ & 4 & $0.950$ & $0.050$ & $16.64^\circ, 134.99^\circ, 164.45^\circ, 41.15^\circ$ & $[0.573\pi, 1.427 \pi]$ & 5.49 \\
\rowcolor{Apricot}%
Octopus7 (HV) & 7; $13\pi$ & 6 & $0.963$ & $0.037$ & $97.35^\circ, 110.97^\circ, 57.5^\circ,$ & $[0.553\pi, 1.447\pi]$ & 7.52 \\
& & & & & $83.57^\circ, 117.18^\circ, 70.46^\circ$ & & \\
\rowcolor{White}%
Octopus9 (HV) & 9; $17\pi$ & 8 & $0.971$ & $0.029$ & $7.24^\circ, 136.39^\circ, 178.93^\circ, 23.34^\circ,$ & $[0.542\pi, 1.458\pi]$ & 9.54 \\
& & & & & $18.93^\circ, 152.97^\circ, 158.04^\circ, 38.38^\circ$ & & \\
\hline
\end{tabular}
\captionsetup{justification=raggedright,singlelinecheck=false} 
\caption{
Rotation angles of ultra-passband composite half-wave plates, which produce ultrasquare conversion in the phase retardation range.
The last two columns give the performance measures for Ultra-PB$N$ composite retarders --- the phase-shift deviation range $[\pi (1-\epsilon_0), \pi (1+\epsilon_0)]$ wherein the ultra-passband conversion efficiency is above the value $0.9$, and rectangularity $\varkappa$ for $\alpha = 0.1$ benchmarking (see \cite{gevorgyan2025}). The term Octopus$N$ is attributed to Ultra-PB$N$ composite retarders because of their resemblance in appearance. Note that the total number of alternations over the entire range is equal to the number of inflection points on either the left or right half of the range.
}
\label{Table:Ultra-PB}
\end{table*}

\begin{figure}[htbp]
  \centering
  \begin{subfigure}[b]{1\textwidth}
    \centering
    \includegraphics[width=1\textwidth]{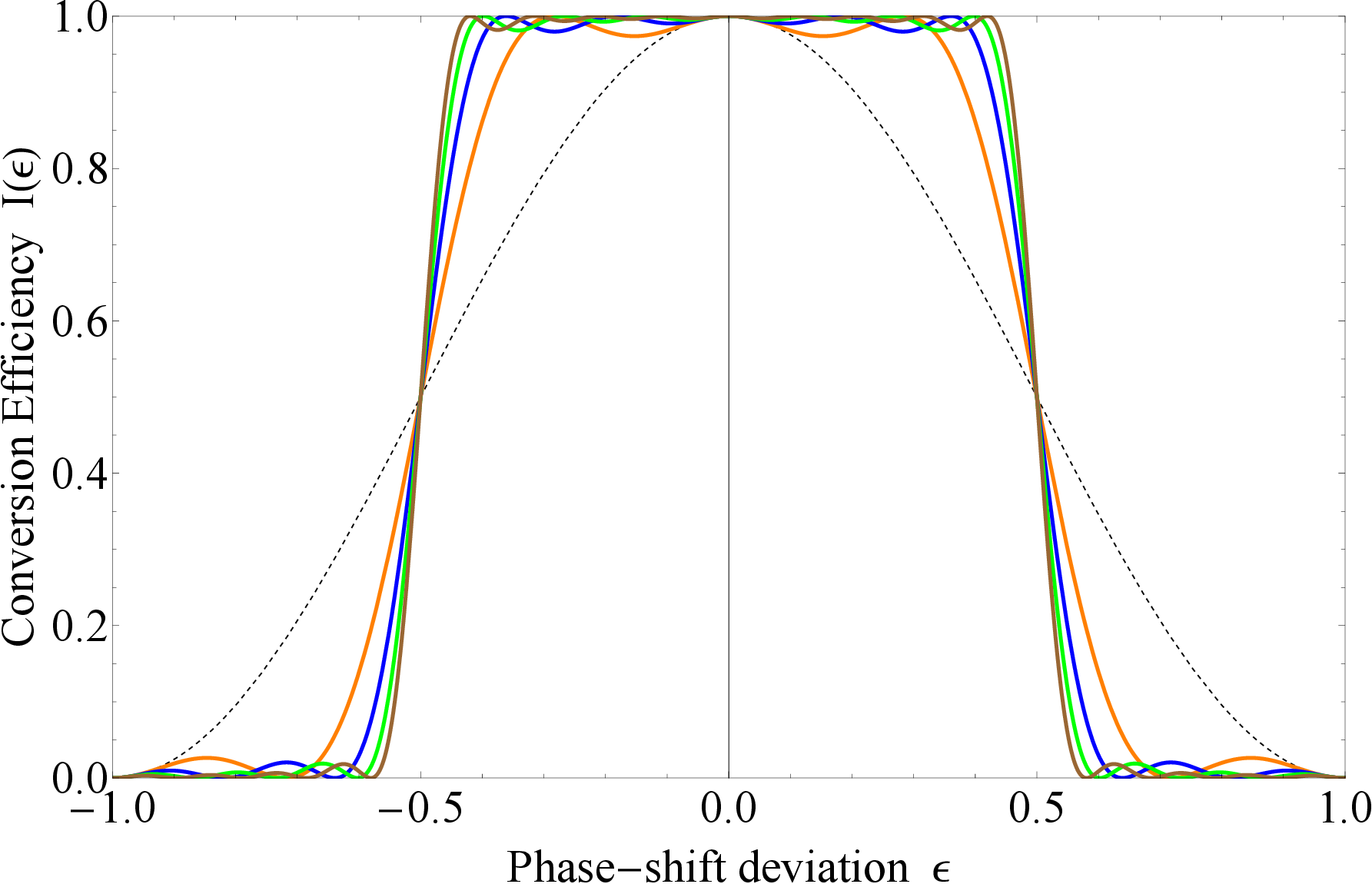}    
    \caption{Figure as a whole.}
    \label{fig:sub1}
  \end{subfigure}
  
  \begin{subfigure}[b]{1\textwidth}
    \centering
    \includegraphics[width=1\textwidth]{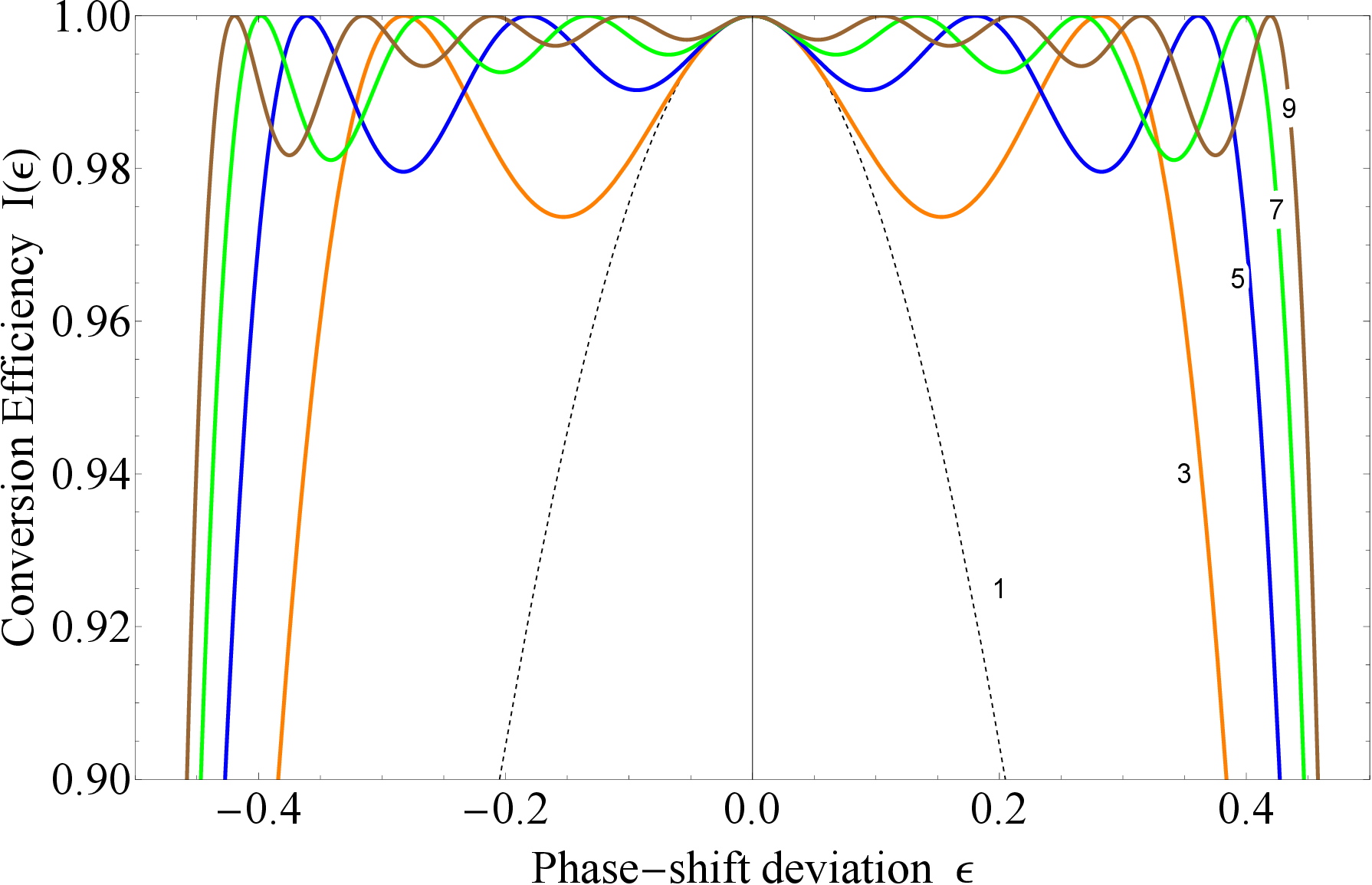}    
    \caption{Figure at the top and at the central part of the pulse area error bandwidth.}
    \label{fig:sub2}
  \end{subfigure}
\end{figure}

\addtocounter{figure}{-1}
\renewcommand{\thesubfigure}{c} 
\begin{figure}[htbp]
  \centering
  \begin{subfigure}[b]{\textwidth}
    \centering
    \includegraphics[width=\textwidth]{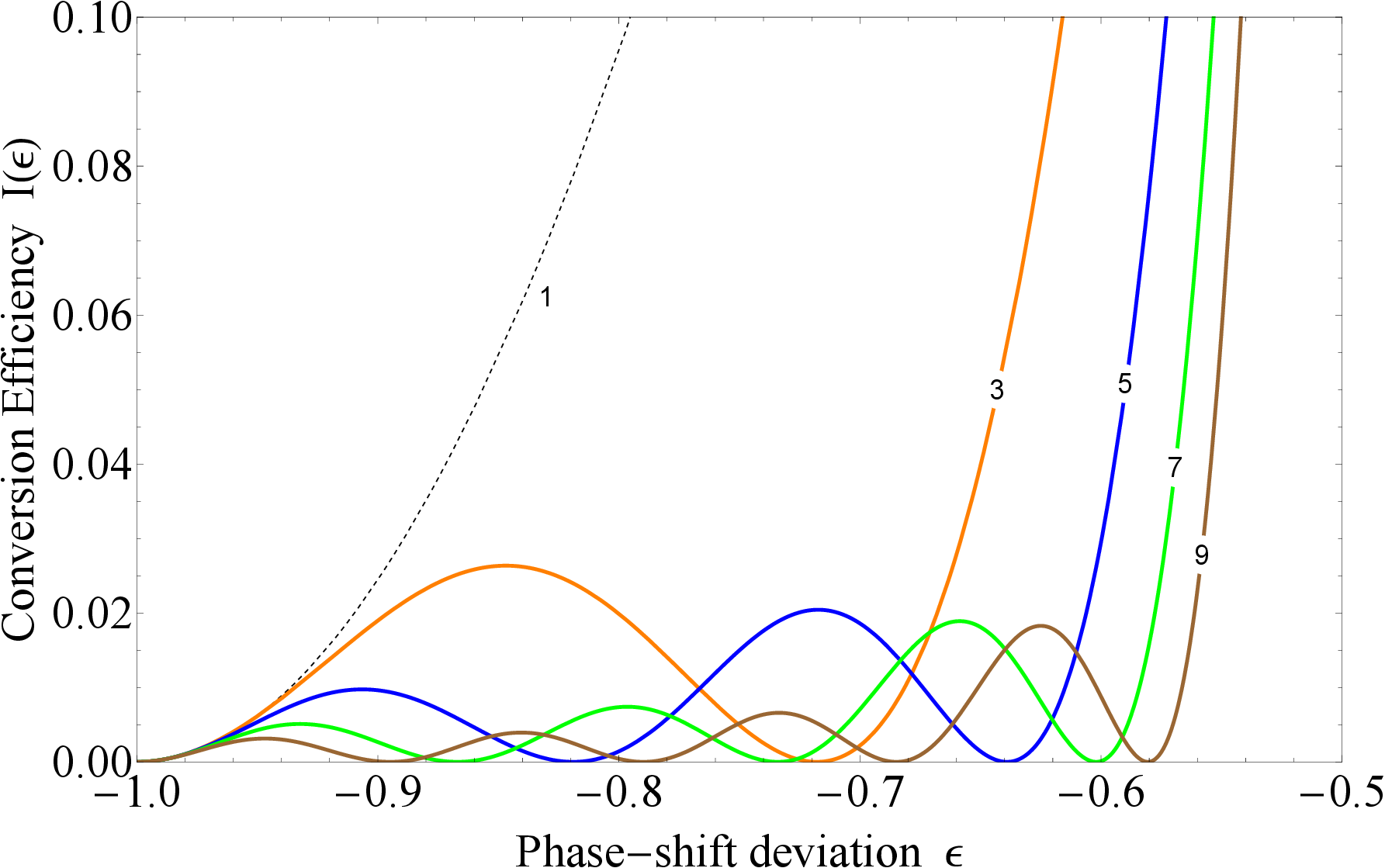}    
    \caption{Figure at the bottom and at the negative edge of the pulse area error bandwidth.}
    \label{fig:sub3}
  \end{subfigure}  
  \captionsetup{
    width=\textwidth,
    justification=raggedright,
    singlelinecheck=false
} 
  \caption{Conversion Efficiency $I(\epsilon)$ of ultra-passband composite half-wave plates in HV basis. The numbers $N$ on the curves refer to composite sequences Ultra-PB$N$ (named Octopus$N$) listed in Table~\ref{Table:Ultra-PB}. The curves have $k_{b,n} = N-1$ alternations on the top and on the bottom of the plot, respectively (total of $k = 2 k_{b,n} = 2 (N-1)$).  \color{black}}
  \label{fig:Ultra-PB}
\end{figure}

\acknowledgments
HLG acknowledges support from the Higher Education and Science Committee of Armenia in the frames of the research project 21AG-1C038 on \textit{Methods of Information Theory in Statistical Physics and Data Science}.


\end{document}